\documentclass{webofc}

\usepackage[varg]{txfonts}   
\usepackage{hyperref}
\usepackage{url}
\usepackage{subcaption}
\usepackage{algorithm}
\usepackage{algpseudocode}
\usepackage{needspace}
\RequirePackage{orcidlink}
\hypersetup{colorlinks=true,citecolor=blue,urlcolor=blue,linkcolor=blue}
\begin{document}
\title{Automated tuning of GPU kernel parameters via RunTime Compilation for the ALICE Online reconstruction}
%
%

\author{\firstname{Gabriele} \lastname{Cimador}\inst{1,2}\orcidlink{0009-0007-2954-8044}\fnsep\thanks{\email{gabriele.cimador@unito.it}}
}

\institute{Università and INFN Torino
\and
           CERN
          }

\abstract{The ALICE GPU TPC reconstruction is implemented by many GPU functions (kernels). Each kernel requires a block and a grid size to control GPU thread spawning, and may also need additional parameters like memory buffer sizes or pre-processing flags. Moreover, ALICE undertakes an aggressive GPU optimization by mapping grid and block sizes to launch bounds, optional compiler hints affecting hardware resource usage. By exploiting RunTime Compilation, this compile-time optimization is made available at runtime, unlocking a further level of performance tuning. Several kernels may run concurrently on the GPU, sharing resources and thus making these parameters interdependent. This makes manual tuning extremely time-consuming and complex. To effectively exploit this enhanced runtime optimization, an automated tool for tuning GPU kernels has been developed. The tuning is steered by Bayesian Optimization and, through the GPU profiler, it transparently extracts the kernels' performance metrics. In this way, precise evaluations are possible for an ensemble of concurrent kernels, without modifying the target application code. The tuner has been successfully employed to optimize ALICE TPC reconstruction software, achieving gains from 7\% to 17\% across different GPU models when reconstructing real Pb--Pb data, with a stable $\approx$7\% on the production EPN GPUs. Since GPU TPC reconstruction dominates processing time during data taking, this results in significant time and energy savings. In addition, ALICE can dynamically load optimal parameters for different beam types, interaction rates, and GPU models. Finally, the tuner will be exploited by ALICE to fairly compare different GPU models and vendors for future hardware purchases.
}
\maketitle

\section{Introduction}
\label{intro}
The ALICE experiment \cite{alice-experiment} is the dedicated heavy-ion experiment at the Large Hadron Collider (LHC) at CERN. After the Long Shutdown 2 upgrades, the experiment operates in continuous readout \cite{alice-ls2-upgrades}. ALICE also introduced O$^2$, its computing framework for online and offline reconstruction, analysis and simulation; its computing model also moved from processing events to process 2.8 ms TimeFrames (TFs) of raw data as its basic processing unit \cite{alice-o2-tdr}. Moreover, the increased collision rate and continuous readout lead to a significant increase of the data rate coming from the detectors, reaching up to 3.5 TB/s during data taking, which is unsustainable to directly store to disk or tapes. ALICE thus performs online compression in two phases: first an FPGA-based computing farm executes zero suppression, reducing the rate up to 900 GB/s. Then, the TFs are sent and processed on a second computing farm named Event Processing Nodes (EPNs), where a high level compression and calibration is performed, storing the Compressed TFs (CTFs) to a temporary disk buffer \cite{alice-o2-tdr}. To reduce data entropy and to perform online calibration, full TPC tracking is executed during data taking on this farm. Since TPC data represent 90\% of the total share, online TPC tracking is the heaviest online processing task. The EPN farm is equipped with 2800 AMD GPUs and the TPC tracking is carried out on such devices. As the GPUs have to reconstruct an input data stream of 900 GB/s online, they are fully utilized during data taking, and GPU TPC tracking takes 99\% of the relative online processing time, making it a time critical process. As a result, every optimization on the GPU TPC code directly translates into an optimization of the data taking processing time \cite{rohr-grid-run3}. Moreover, when the resources are available on the EPNs, the offline reconstruction is executed there, as if it were a GRID site; the same GPU tracking code is hence also used for offline reconstruction, so tuning improvements benefit both online and offline processing.

\section{TPC particle tracking on GPU}
\begin{figure}[H]
\centering
\includegraphics[width=0.9\textwidth]{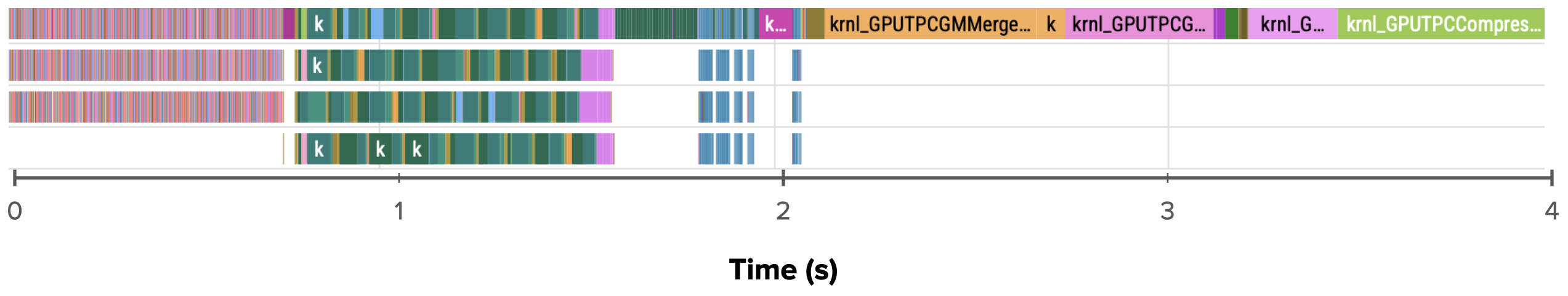}
\caption{Timeline of the processing of the TPC GPU reconstruction for 1 TF. Time flows from left to right, and each row is a different GPU stream. Each colored rectangle is the execution of a kernel on the GPU; one color represent always the same kernel.}
\label{fig-1}       
\end{figure}

The TPC reconstruction is a complex GPU application that is composed of many kernels, i.e. the functions executed on the device. Figure \ref{fig-1} shows how one TF, i.e. 2.8 ms of data, is reconstructed on the GPU (TPC data only). The processing is composed of subsequent steps, each one computing a specific part of the tracking, e.g. clusterization, tracklet finding, tracklet merging, entropy coding. Each step is implemented via multiple kernels, which can run on a single stream or concurrently on the device using multiple streams. Each kernel thus runs in a different scenario: some kernels can exploit the entirety of the device, as they run solely on the GPU; other kernels share the device resources like compute cores, registers and shared memory.
The amount of resources used by each kernel can be tuned by changing several per-kernel parameters: grid and block size, shared memory cache size, and kernel specific parameters. ALICE imposes a further level of control over the GPU resources utilized by the kernels by setting, for each kernel, a compiler hint named \textit{launch bounds}. The launch bounds guide the compiler to allocate resources (mainly registers) and influence the compiler's occupancy decisions per kernel; they are implemented by a pair of integers: the \textit{maximum threads per block} that will be used at runtime, and optionally the \textit{minimum blocks per Streaming Multiprocessor (SM)} that should be active. Since launch bounds are set at compile time, O² enforces compatibility at runtime by setting the block size of a kernel to the maximum block size specified in the launch bounds, and the runtime grid size as the product of the minimum blocks per SM and the number of SMs on the target GPU. In this way, the compiler hints are always enforced.\\
O² also employs RunTime Compilation (RTC) which makes compile-time settings, including launch bounds and static shared memory buffers, tunable at runtime. This is achieved by shipping the kernel source code in the GPU library, allowing recompilation on the fly with different configurations. RTC was originally introduced to eliminate runtime-known dead branches \cite{rohr-gpu-framework-2025}, but now can also load a custom set of parameters for the selected runtime GPU. For the GPU TPC reconstruction, the loaded configuration file contains more than 50 tunable parameters. Many kernels also run in parallel, making the parameters interdependent and requiring them to be tuned together, enlarging the search space exponentially. Manual tuning, for such a complex GPU application, becomes extremely time expensive.

\section{Automated tuner for GPU parameters}
To navigate this search space, an automated tuner has been developed, built around three design choices: how to decompose the problem, what to measure, and how to search.
\subsection{Search space decomposition}
Some kernels are executed concurrently, thus changing the value of one parameter would change the amount of resources used, affecting concurrently running kernels. Kernels that do not execute at the same time though, are independent and could in principle belong to a different search space. To reduce the global search space dimension but still obtain the same correctness, the application has been partitioned into ensembles of concurrently running kernels, representing a search space each. There is not a 1:1 correspondence between steps and tracking phases; sequential kernels within the same phase form separate steps (e.g. track merging), while concurrent kernels across multiple streams are grouped into a single step (e.g. clusterization). In this way, each step can be tuned in isolation, reducing the $>50$ parameters search space into smaller, decoupled subsets.
\subsection{Tuning metric}
The objective function used by the tuner is the step walltime. To make the tuner as transparent and as automated as possible, this metric is obtained through the GPU profiler. Since O$^2$ is vendor-agnostic, and one of the aims of this tuner is to obtain an optimized set of parameters for different GPUs, it is hence required to support both Nvidia and AMD profilers. To preserve kernel concurrency across streams, Nsight Systems \cite{nsight-systems} has been chosen for tuning Nvidia GPUs, as it does not serialize the kernels and provides a full overview of the timeline of the application. For AMD GPUs, \texttt{rocprofv2} \cite{rocprofv2} has been chosen to profile HIP kernels, as it also provides a way to visualize the timeline of execution of the GPU application. Via command line flags, it is possible to dump a JSON or CSV representation of the timeline of execution. The tuner filters entries by step, takes the earliest start and latest end timestamp, and computes their difference to obtain the step duration, without inserting hardcoded timers in the application code.
\subsection{Optimization algorithm}
This optimization problem falls into the realm of black-box optimization: modeling the influence of the parameters on the step walltime would be too complex, and thus there is no access to even an approximated gradient. This is a well-known problem in the machine learning field, where Bayesian optimization is the standard approach to hyperparameter tuning. By building a probabilistic model based on past observations, Bayesian optimization algorithms sample the next configuration where good results are more likely and where there is greater uncertainty about the objective function. Given the past success of the Optuna framework \cite{optuna-akiba2019} in ALICE \cite{volkel-mc-toolchain}, this framework with the Tree Parzen Estimator algorithm \cite{bergstra2011tpe} has been chosen to drive the tuner in the search space.
\subsection{Tuning initialisation and loop}
At initialization, the tuner queries the runtime GPU for the warp size, the maximum threads per SM, the registers per SM, the shared memory per SM and per block, and the maximum blocks per SM that can be active. Then, the search space is defined. The block size (and thus launch bound) range can go from \texttt{warp size} to the maximum block size allowed by the GPU, in steps of \texttt{warp size}s. The effective blocks per SM is derived from the sampled block size and an SM fraction, which is sampled as a decimal from 0 to 1, as detailed in Algorithm~\ref{alg:tuning-loop}. Other custom parameters might be either booleans or fixed ranges of integers/floats. Since all tuned steps are independent, there is no reason to compile and benchmark the application for each step to tune. The tuner thus can handle the tuning of multiple steps in parallel, by sampling the configuration from each Optuna study, aggregating the overall parameter list, runtime-compiling and benchmarking once. In this way, the time for the tuning of the whole application is greatly reduced, so the total tuning time is dominated by the step with the largest search space, rather than scaling with the number of steps. A full tuning run for all steps typically converges within 400 trials, taking approximately 2 hours on an NVIDIA RTX 6000 Pro Max-Q.\\
The tuning loop is summarized in Algorithm~\ref{alg:tuning-loop}. It has been implemented mainly in Python, with some C files to query the GPU hardware limits and shell scripting to launch the application; the tuner repository can be found on its \href{https://github.com/cima22/O2GPU-autotuner}{GitHub}.
\begin{algorithm}[h]
\caption{Tuning loop}\label{alg:tuning-loop}
\begin{algorithmic}[1]
\For{each trial}
    \For{each active step $s$}
        \State Sample $\text{block\_size}_s$, $\text{SM\_fraction}_s$, custom params from Optuna study $s$
        \State $\text{max\_blocks\_per\_SM}_s \gets \lfloor \text{max\_threads\_per\_SM} \;/\; \text{block\_size}_s \rfloor$
        \State $\text{blocks\_per\_SM}_s \gets \text{SM\_fraction}_s \times \text{max\_blocks\_per\_SM}_s$
    \EndFor
    \State Aggregate all parameters; RT-compile application
    \If{compilation fails}
        \State Identify failing step(s) from build log; remove from active steps; retry
    \EndIf
    \State Inspect generated fatbins for register and shared memory usage
    \State Profile application; extract per-step walltime from profiler trace
    \For{each active step $s$}
        \State Report step duration to Optuna study $s$
    \EndFor
\EndFor
\end{algorithmic}
\end{algorithm}

\newpage
\section{Tuning results}
The tuner has been tested on a broad range of graphics cards to assess the quality of the tuning for different types of cards, like server, workstation or gaming GPUs. The data used were recorded 2024 Pb--Pb TFs at $\sqrt{s_{NN}} = 5.36\ \mathrm{TeV}$, with an average of $8.75 \times 10^7$ TPC clusters per TF. During the tuning phase, the tool utilized only the first TF from this set, i.e. TF number 0. For each trial, the GPU TPC reconstruction was executed three times, and the average step walltime was reported to the Optuna studies. The tuner was left running for three hours for each GPU, ensuring that at least 400 trials were executed (usually enough to converge). After collecting the optimal sets found by the tuner, the TPC reconstruction was executed on the remaining TFs, and the average TF processing walltime out of ten runs was collected per TF.
\subsection{Gain across GPU models}
\begin{figure}[h]
\centering
\includegraphics[width=0.9\textwidth]{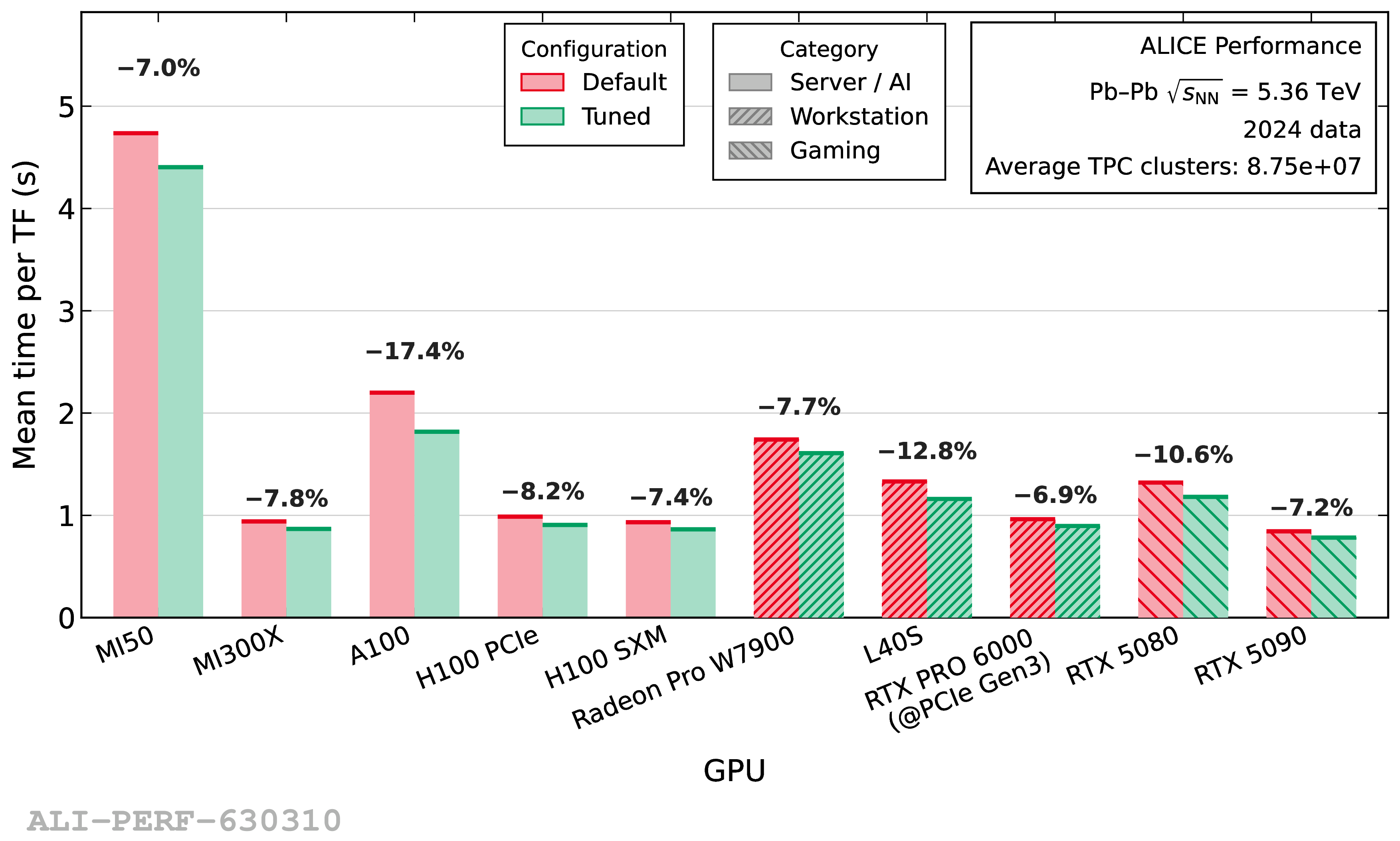}
\caption{Comparison of mean TF processing walltime between default parameters and optimized parameters found by the tuner, studied across different GPU types and vendors.}
\label{fig-comp-gpus}
\end{figure}

Figure \ref{fig-comp-gpus} shows the comparison of the mean walltime per TF between the default parameters hardcoded so far in O$^2$ versus the optimal parameters found by the tuner for that GPU, averaged over 50 TFs from the same Pb--Pb production. The gain, computed as $\frac{T_{def} - T_{opt}}{T_{def}} * 100$, varies from 7\% to 17\% between GPUs, confirming the effectiveness of the tuning approach. The different gains between GPUs show how a custom parameter set is actually needed, as the default parameters were more suited for some GPUs and less for others. Overall, the tuner was able to find a better configuration across all types of GPUs tested: server/AI, workstation and gaming.
\subsection{Gain across fluctuations in detector occupancy}
\begin{figure}[htbp]
\centering
\begin{subfigure}[b]{0.855\linewidth}   
    \centering
    \includegraphics[width=\linewidth]{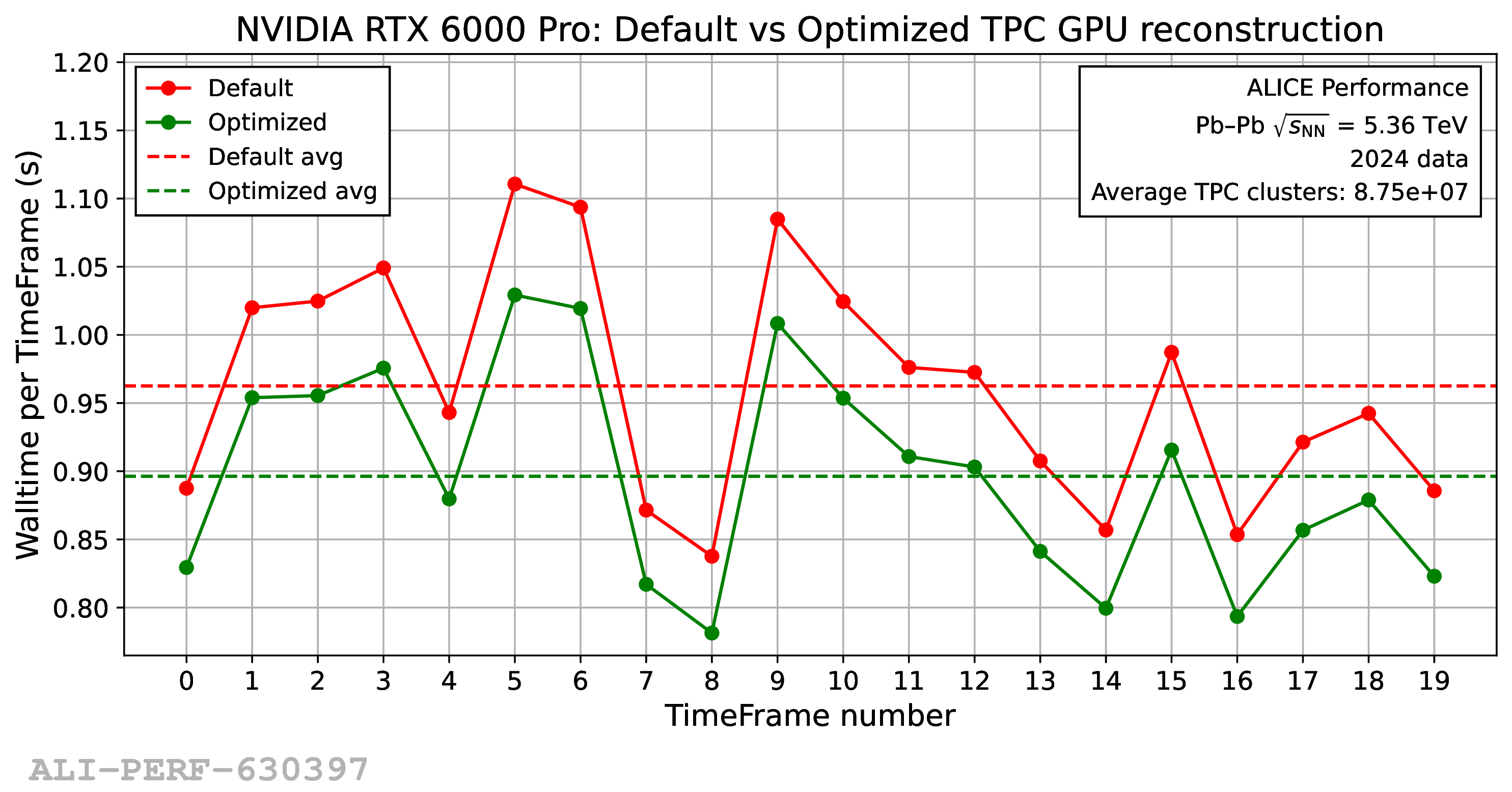}
    \caption{NVIDIA RTX 6000 Pro Max-Q}
    \label{fig:tuning-rtx6000pro}
\end{subfigure}
\vspace{1em}                          
\begin{subfigure}[b]{0.855\linewidth}   
    \centering
    \includegraphics[width=\linewidth]{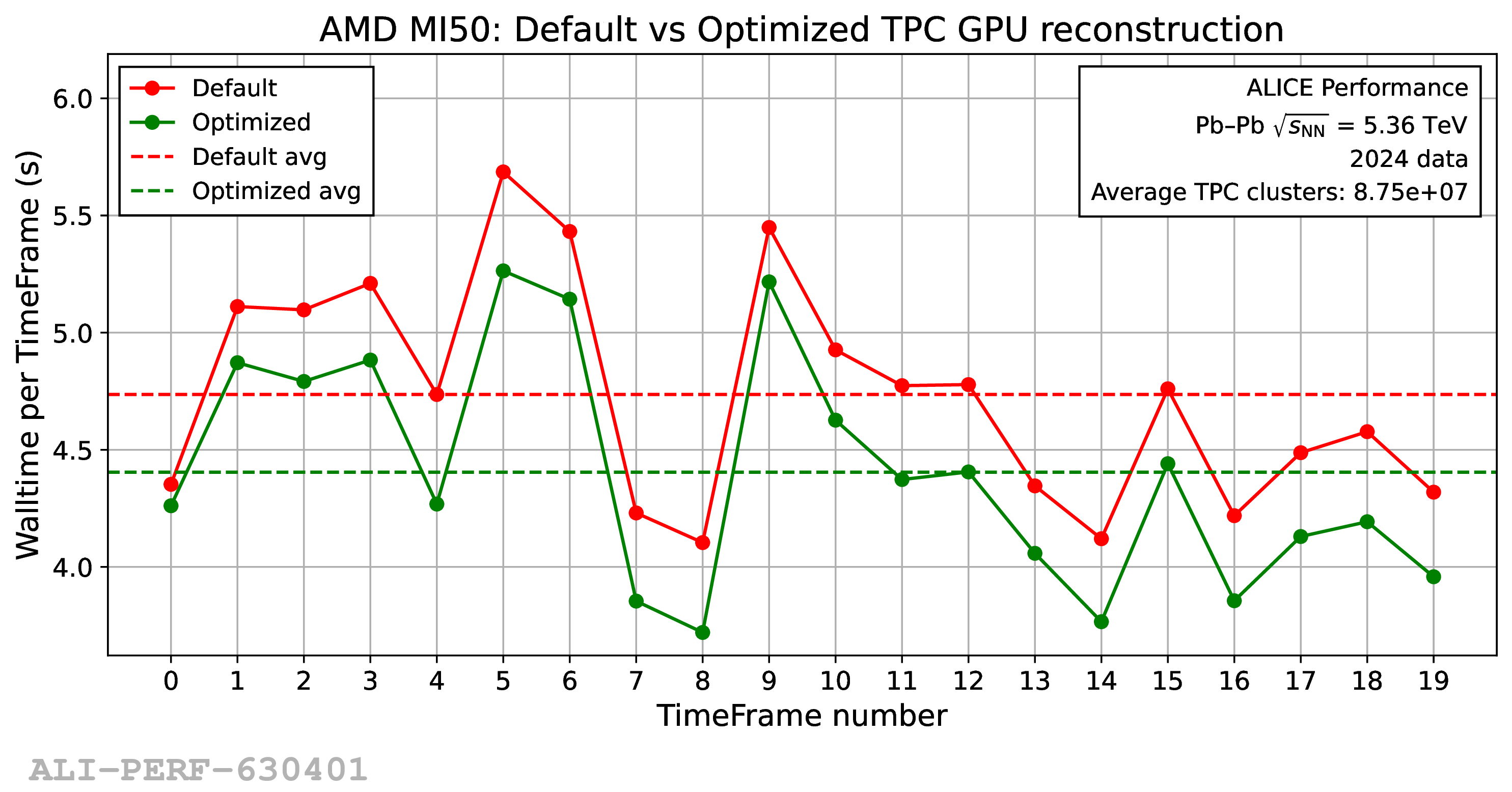}
    \caption{AMD MI50}
    \label{fig:tuning-mi50}
\end{subfigure}
\caption{Walltime per time frame for TPC GPU reconstruction with default and RTC-tuned kernel
parameters, on (a) an NVIDIA RTX~6000~Pro Max-Q and (b) an AMD MI50, over 20 consecutive Pb--Pb time
frames at $\sqrt{s_{\mathrm{NN}}}=5.36$~TeV (2024 data, average of $8.75\times10^{7}$ TPC clusters
per time frame). Dashed lines mark the average walltime of each configuration.}
\label{fig:tuning-generalisation}
\end{figure}

ALICE cannot retune per TF during data taking, thus it is important to check if the tuner is able to generalize across TFs with fluctuations in detector occupancies. Figure \ref{fig:tuning-rtx6000pro} and Figure \ref{fig:tuning-mi50} show the TF processing walltime of different TFs within the same Pb--Pb production; the tuner used only TF 0, i.e. the leftmost point in the x-axis, for finding the optimal set of parameters. The tuner was able to generalize well, bringing a stable gain over all TFs, showing how a single tuning can be beneficial in production and generalize over varying occupancy. The default and tuned curves fluctuate together, showing how the speedup is structural and does not overfit TF 0's characteristics. For the RTX 6000 Pro Max-Q, the mean gain across TFs was $6.88\% \pm 0.29\%$, while for the MI50 (EPN production GPUs) $7.01\% \pm 1.95\%$, with spikes up to 11\%. In these proceedings, only Pb--Pb data is discussed; pp data with significantly lower occupancies require retuning.
\needspace{8\baselineskip}
\subsection{Analysis of the optimal configurations}
\begin{figure}[h]
\centering
\includegraphics[width=0.9\textwidth]{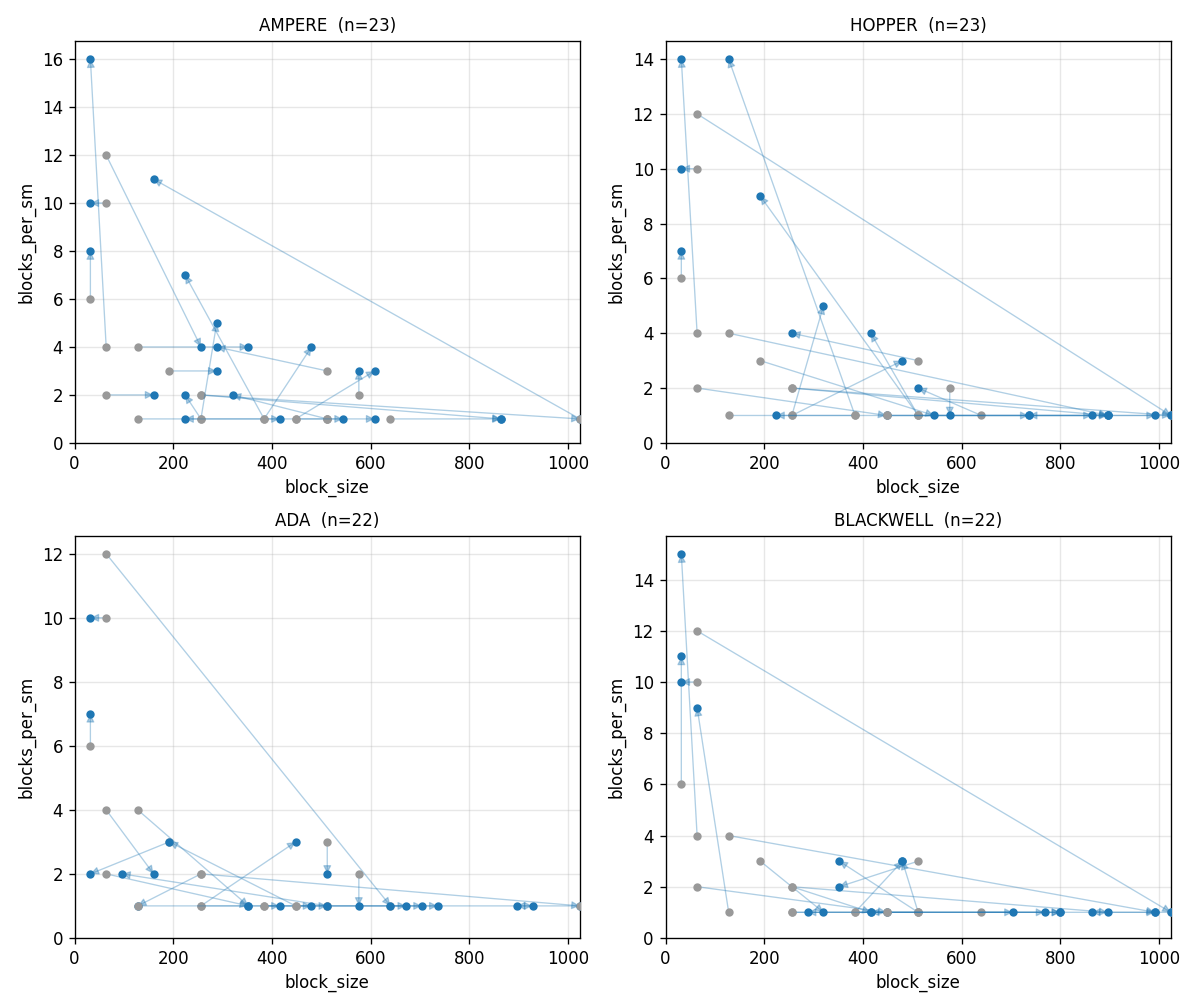}
\caption{Per-kernel launch configurations in the (block size, blocks
per SM) plane for four Nvidia architectures. Grey dots mark the default parameters; blue dots mark the optimized values found by the tuner; arrows indicate the direction of change.}
\label{fig:sweet-spots}
\end{figure}

Beyond the pure speedup, the tuner's output can be used to study how optimal configurations vary across GPU architectures. Figure \ref{fig:sweet-spots} shows the per-kernel launch configurations in the (block size, blocks per SM) plane, comparing the O$^2$ defaults with the optimized values after tuning. The tuner does not push all kernels in a uniform direction. Rather, some migrate toward configurations with small block sizes and many blocks per SM (targeting high occupancy), while others move toward large block sizes with few blocks per SM, aiming for larger resources per thread. This reflects the different resource requirements of the tracking steps: memory-bound kernels benefit from high occupancy, while register-intensive kernels benefit from fewer concurrent threads per SM. Moreover, the balance between these two regimes shifts across architectures. On Blackwell, the split is the most pronounced, with a cluster of kernels at small block sizes and high blocks per SM and a separate group spread along one block per SM. Even
within the Ampere generation, the tuner finds non-trivial changes: the defaults were originally tuned for gaming Ampere GPUs (compute capability 8.6), and the optimizer shifts several kernels when targeting the A100 (compute capability 8.0), showing that different GPU variants within the same architecture can require distinct configurations. These architecture-dependent optima are precisely what RTC enables each GPU to load at runtime.

\needspace{8\baselineskip}
\section{Conclusions}
The ALICE experiment developed an automated tuner to find optimal parameters for its GPU kernels. Thanks to RTC, the parameter set involved also compile-time parameters such as launch bounds and static shared memory allocations, which now can be loaded at runtime. By reducing the search space to decoupled independent sets, and parallelizing each optimization study, the tool is able to efficiently find an optimal set of parameters per GPU, showing gains from 7\% to 17\% across a broad range of GPU models and a
stable $\approx$7\% on the production EPN GPUs for Pb--Pb data taking. The optimized parameters generalize across time frames with fluctuations in detector occupancies, confirming that a single tuning run is sufficient for production use. Analysis of the optimized configurations reveals that different kernels require opposite launch strategies: high occupancy versus low occupancy with more per-thread resources, and that these optima shift across GPU architectures and even between variants of the same generation. The ALICE O$^2$ repository stores the per-architecture optimized parameters, which then are converted to parameter files that through CVMFS can be loaded at runtime for the specific GPU.\\
This tool will also be useful for fair GPU benchmarking, enabling apple-to-apple comparison between GPU models by using the optimal configuration for each. This will be particularly helpful for future hardware purchases, including the upgrades for Run 4.

%
%
%

\end{document}